\documentclass[%
 reprint,
 amsmath,amssymb,
 aps,
]{revtex4-2}

\usepackage{graphicx}
\usepackage{dcolumn}
\usepackage{bm}

\usepackage{amsmath, amssymb, mathrsfs, hyperref}
\begin{document}

\preprint{APS/123-QED}

\title{All-order logarithmic tails from gravitational scattering}

\author{Dima Fontaine}
 \email{dima.fontaine@ens-lyon.fr}
\affiliation{%
ENS de Lyon, CNRS, LPENSL, UMR 5672\\
69342 Lyon cedex 07, France
}%

\date{\today}

\begin{abstract}
We uncover a simple iterative mechanism that reproduces, at arbitrary post-Minkowskian order, a common angular sector to the all-order universal logarithmic tail conjectures given in \cite{Alessio:2024onn, Karan:2026jzs}. This relies on studying, in position space, the non-linear Einstein equations in a generic four-dimensional classical scattering and identifying a specific quadratic interaction that generates the conjectured tails. Within the conjectured waveform, we establish the cancellation of explicit massless-momentum dependence and logarithmic translation invariance of the difference of the tail coefficients.
\end{abstract}

\maketitle

\setlength\parindent{0pt}
\section{\label{Section:Introduction}Introduction}
In gauge theories, \textit{soft theorems} describe the factorisation properties of quantum scattering amplitudes in the presence
of a soft massless gauge boson
\cite{Low:1954kd, Low:1958sn,Weinberg:1964ew, Weinberg:1965nx, Burnett:1967km, Gross:1968in,Jackiw:1968zza}.
In the case of gravity, the leading \textit{soft factor} \cite{Weinberg:1965nx}
depends exclusively on the initial and final scattering
data and is insensitive to the details of the scattering
process. Over the past decade, soft theorems have been
revisited through the lens of the \textit{infrared triangle} \cite{Strominger:2017zoo}, 
which relates soft theorems, asymptotic symmetries and
memory effects. In particular, it was established in \cite{Strominger:2013jfa, He:2014laa}
that the leading soft graviton theorem, BMS supertranslations \cite{Bondi:1962px, Sachs:1962wk, Sachs:1962zza}
and the displacement memory effect \cite{Zeldovich:1974gvh, Braginsky:1985vlg,Braginsky:1987kwo, Christodoulou:1991cr} are equivalent
manifestations of infrared physics. Further work uncovered, at tree-level, a similar structure involving the subleading soft graviton theorem \cite{Cachazo:2014fwa}, BMS superrotations \cite{Barnich:2009se, Barnich:2010eb, Barnich:2011mi, Kapec:2014opa, Campiglia:2014yka, Campiglia:2015yka} and the spin memory effect \cite{Pasterski:2015tva}.\\

Unlike the leading soft graviton theorem, subleading soft graviton theorems are not protected against loop corrections \cite{Bern:2014oka, He:2014bga, Bern:2014vva}. In four dimensions, these corrections spoil the analyticity of the
tree-level soft hierarchy and introduce logarithmic terms of the form $\omega^k (\log \omega)^{k+1}$ in the soft
expansion \cite{Laddha:2018myi, Sahoo:2018lxl}, resulting in the so-called \textit{logarithmic soft graviton theorems}, whose universality has been established for $k=0$ and conjectured for $k>0$ \cite{Krishna:2023fxg}.
Upon a classical limit, these soft theorems retain a non-vanishing contribution, the \textit{classical logarithmic soft graviton theorems}. This contribution originates in the long-range nature of gravity, which induces logarithmic deviations in the asymptotic trajectories of the scattering particles. Together with the non-linear propagation of gravitational
radiation, they give rise to early- and late-time tails in the gravitational waveform of the form
$(\log|u|)^{k}/u^{k+1}$ whose universality has been demonstrated for $k=0,1$ and conjectured for $k \geq 2$ \cite{Damour:1985cm, Blanchet:1992br,Laddha:2018rle, Laddha:2018myi, Sahoo:2018lxl, Laddha:2018vbn, Saha:2019tub, Sahoo:2020ryf, Sahoo:2021ctw}.
The $k=0$ case corresponds to the logarithmic
soft graviton theorem, extensively discussed from various
perspectives in \cite{Agrawal:2023zea, Choi:2024ygx, Alessio:2024wmz,Geiller:2024ryw,Alessio:2024onn, Choi:2024ajz,Boschetti:2025tru,Boschetti:2026gfd,Boschetti:2026ogm, Compere:2026jmk, Compere:2026mdj, Compere:2026vvi,Choi:2026hkp}.\\

Recently, the entire tower of logarithmic tails was derived in \cite{Karan:2026jzs} for
generic scattering processes in the Newtonian limit, revealing a discrepancy with the earlier conjecture of \cite{Alessio:2024onn} for generic multiparticle scattering. Building on these results, the authors proposed a new all-order relativistic conjecture passing several non-trivial consistency checks and agreeing with the subsequent subleading post-Newtonian analysis of \cite{Karan:2026wyw}. A systematic derivation directly from the non-linear Einstein equations, however, remains outstanding.\\ 

In this Letter, we uncover a simple iterative mechanism within the non-linear Einstein equations that generates logarithmic asymptotic tails at arbitrary fixed post-Minkowskian (PM) order. Building on the position-space approach of \cite{Compere:2026vvi} for $k=0$, we show that this mechanism, together with the asymptotic matter contribution, reproduces the $(\log|u|)^{k}/(ru^{k+1})$ tails conjectured in \cite{Alessio:2024onn} and \cite{Karan:2026jzs} in the harmonic sector $\ell \geq k+1$ at order $G^{k+2}$. Remarkably, although the two conjectures differ for generic multiparticle scattering, they coincide upon restriction to this sector. The restriction to this sector is motivated by the radial hierarchy of the Einstein equations, through which these tails source contributions of the form $(\log|u|)^{k+1}/r^{k+2}$ via successive angular differential operators that annihilate the $\ell \leq k$ sector. In forthcoming work \cite{Fontaine:FollowUp}, following the methods of \cite{Compere:2025tzr, Compere:2026vvi}, we show that these contributions can help define new classical conserved quantities at spatial infinity. Furthermore, within the conjectured waveforms, we demonstrate the cancellation of the explicit dependence on outgoing massless momenta at every logarithmic order, generalising the results of \cite{Sahoo:2018lxl, Sahoo:2021ctw}, and establish the logarithmic translation invariance of the difference between the early- and late-time tail coefficients, as proposed in \cite{Boschetti:2025tru}. Further technical details and extensions will be presented in a companion paper \cite{Fontaine:Companion}.
\newpage

\section{Scattering at $n$PM order}
We set $c=1$. We work in the post-Minkowskian (PM) formalism (see \textit{e.g.} \cite{Blanchet:2013haa} for a review) and define the \textit{gothic metric} $\mathfrak{h}$ as
\begin{equation}
    \mathfrak{h}^{\alpha \beta} \equiv \sqrt{-g} g^{\alpha \beta} - \eta^{\alpha \beta},
\end{equation}
with $g^{\alpha \beta}$ the inverse spacetime metric and $\eta^{\alpha \beta}=\mathrm{diag}(-1,1,1,1)$ the Minkowski metric in Cartesian coordinates ($t ,x^i$). Throughout this Letter, we retain Cartesian indices while organising the asymptotic expansions in powers of the radial distance $r$, the retarded time $u$ and the direction of observation $n^i$, defined as 
\begin{equation}
    r\equiv \sqrt{x^ix_i}, \quad u\equiv t-r, \quad n^i\equiv x^i/r.
\end{equation}
Harmonic decompositions are performed componentwise in the Cartesian basis, such that the sphere Laplacian $D^2$ acts as a scalar differential operator on each component of $\mathfrak{h}^{\alpha \beta}$. In particular, a polynomial of \textit{harmonic degree} $k$ in $n^i$ contains only harmonics with $\ell \leq k$. In the harmonic gauge $\partial_\alpha \mathfrak{h}^{\alpha \beta}=0$, the Einstein equations take the form
\begin{equation}
    \Box \mathfrak{h}^{\alpha \beta}= 16 \pi G\, \tau^{\alpha \beta}\,, \label{Eq:EinsteinEqsHarmonic}
\end{equation}
with $\Box$ the Minkowski d'Alembertian and 
\begin{equation}
    \tau^{\alpha \beta} \equiv |g| T^{\alpha \beta} + \dfrac{1}{16 \pi G}\, \Lambda^{\alpha \beta}\,,
\end{equation}
where $T^{\alpha \beta}$ is the matter stress-energy tensor and $\Lambda^{\alpha \beta}$ is the non-linear gravitational source.\\

We consider a generic classical scattering process in which an arbitrary number of incoming massive particles interact within a finite scattering region, from which emerge an arbitrary number of outgoing massive particles and gravitational radiation. We impose retarded boundary conditions, with no incoming gravitational radiation. We denote by $L$ the characteristic size of the interaction region and will show that the asymptotic tails generated by the iterative mechanism are independent of this scale. In the PM formalism, the gothic metric is expanded in powers of the gravitational constant $G$
\begin{equation}
    \mathfrak{h}^{\alpha \beta}(x) \equiv \sum_{n=1}^{+ \infty} G^n \mathfrak{h}^{\alpha \beta}_{(n)}(x)
\end{equation}
and the Einstein equations \eqref{Eq:EinsteinEqsHarmonic} are solved iteratively  
\begin{equation}
    \Box \mathfrak{h}^{\alpha \beta}_{(n)}(x) = T^{\alpha \beta}_{(n)}(x) + \Lambda^{\alpha \beta}_{(n)}(x),
\end{equation}
where $T^{\alpha \beta}_{(n)}$ and $\Lambda^{\alpha \beta}_{(n)}$ denote the coefficients of $G^n$ in the matter and gravitational contributions to the source, respectively.\\

Outside of the scattering region, the matter stress-energy tensor is given by that of point-like massive particles
\begin{equation}\label{Eq:PointStressTensor}
\!\!T^{\alpha \beta}(x) \!=\! \sum_{a} \dfrac{m_a}{\sqrt{-g} } \!\int ds_a \,\dfrac{dX_a^\alpha}{ds_a}\dfrac{dX_a^\beta}{ds_a} \delta^{(4)}(x-X_a(s_a)),
\end{equation}
where we assume that the ingoing and outgoing massive particles of mass $m_a$ follow asymptotic trajectories $X_a(s_a)$ that include an infinite sequence of logarithmic corrections generated by the long-range interaction with the other massive particles \cite{Karan:2026jzs}:
\begin{equation}\label{Eq:Trajectories}
\begin{aligned}
    X_a^{\mu}(s_a) &\supset y_a^\mu + v_a^\mu s_a + G c_a^\mu \log |s_a|\\
   & \hspace{50 pt}+ \sum_{k=2}^{+\infty} G^{k} d_{a, {k}}^\mu \left(\dfrac{\log |s_a|}{s_a}\right)^{k-1},
   \end{aligned}
\end{equation}
where the coefficients are defined separately for the incoming and outgoing particles and where we retain the highest logarithmic power at each PM order only. In particular, we will use 
\begin{equation}
    c_a^\mu= \eta_a \sum_{b\neq a} \dfrac{m_b \left(v_a^\mu  + (v_a \cdot v_b)\left(3- 2(v_a \cdot v_b)^2 \right)v_b^\mu \right)}{\left((v_a \cdot v_b)^2-1 \right)^{3/2}},
\end{equation}
with $\eta_a= \pm 1$ for outgoing or incoming particles, respectively. Although this constitutes an assumption in our derivation, this logarithmic hierarchy of trajectory corrections is supported by explicit relativistic gravitational calculations at first \cite{Sahoo:2018lxl} and second \cite{Sahoo:2020ryf, Bini:2024hme} orders in $G$, as well as by all-order calculations in Newtonian gravity \cite{Karan:2026jzs}. In relativistic electrodynamics, these trajectory corrections are well-established \cite{Karan:2025ndk}. Recently, the leading logarithmic trajectory coefficients have been derived at arbitrary PM order in a relativistic scattering under some additional asymptotic assumptions \cite{Nadai:2026ruw}. Throughout the fixed-PM analysis, the asymptotic masses, velocities and logarithmic deviations are treated as zeroth-order scattering data. The momentum carried away by gravitational radiation therefore contributes beyond the leading PM order at which each logarithmic tail appears. As we will see, the coefficients $d_{a,k}^\mu$ do not contribute to the harmonic sector of the asymptotic tails considered in this Letter.\\

At $n$PM order, the non-linear gravitational source receives contributions from interactions between gravitational fields at lower PM order:
\begin{equation}
\begin{aligned}
\Lambda^{\alpha \beta}_{(n)}(x) &=
    \sum_{k=1}^{n-1} N^{\alpha \beta}[\mathfrak{h}_{(k)}, \mathfrak{h}_{(n-k)}]\\
    &+ \sum_{j+k+l=n}M^{\alpha \beta}[\mathfrak{h}_{(j)},\mathfrak{h}_{(k)},\mathfrak{h}_{(l)}] + ...,
\end{aligned}
\end{equation}
where $N^{\alpha\beta}$ and $M^{\alpha\beta}$ denote quadratic and cubic interactions, respectively, and the dots account for higher-order interactions. Despite the increasing complexity of the non-linear source at successive PM orders, a remarkably simple iterative structure emerges when restricting our attention to the $\ell\geq n-1$ harmonic sector of the $(\log|u|)^{n-2}/(ru^{n-1})$ asymptotic tails, hereafter referred to as the $\log^n$-harmonic sector. As we will demonstrate, the successive gravitational interactions between the 1PM field and the lower-PM logarithmic tails reproduce, together with the asymptotic matter contributions, the conjectured early- and late-time tails in this sector. The relevant interaction is contained in
\begin{equation}\label{Eq:SourceTermTails}
\begin{aligned}
    \Lambda_{(n)}^{\alpha \beta} &\supset N^{\alpha \beta}[\mathfrak{h}_{(1)}, \mathfrak{h}_{(n-1)}](x)\\
    &\supset -\mathfrak{h}_{(1)}^{\mu \nu}(x) \partial_\mu \partial_\nu \mathfrak{h}_{(n-1)}^{\alpha \beta}(x).
\end{aligned}
\end{equation}
The iterative mechanism relies on the special role played by the leading radial contribution to the non-linear gravitational source. As shown in the next Section, the mutual cancellation of the radial powers of an $\mathcal{O}(r^{-2})$ source and the Jacobian of the retarded integral gives rise to a logarithmic enhancement in the collinear regime. Radially subleading sources do not exhibit this collinear enhancement, thereby motivating the restriction to the leading radial order. At this order, the cubic and higher-order interactions are absent, while most quadratic interactions become radially subleading owing to the null character of $q^\mu$ or to the harmonic gauge condition. Apart from a longitudinal contribution proportional to $q^\alpha q^\beta$, which, in the collinear regime, is cancelled by projection on the radiative shear, the remaining interactions are contained in
\begin{equation}\label{Eq:SourceTermTailsGeneral}
	\begin{aligned}
		\Lambda_{(n)}^{\alpha \beta} &\supset \sum_{m=1}^{n-1} N^{\alpha \beta}[\mathfrak{h}_{(m)}, \mathfrak{h}_{(n-m)}](x)\\
		&\supset -  \sum_{m=1}^{n-1} \mathfrak{h}_{(m)}^{\mu \nu}(x) \partial_\mu \partial_\nu \mathfrak{h}_{(n-m)}^{\alpha \beta}(x).
	\end{aligned}
\end{equation}
Finally, at leading radial order, the harmonic gauge condition implies that the contraction of the undifferentiated field with $q_\mu q_\nu$ is independent of retarded time. For $m\geq2$, this contraction vanishes for fields whose leading radial coefficients decay at the early-time corner. In the absence of additional higher-PM Coulombic contributions to this contraction, only the $m=1$ interaction in \eqref{Eq:SourceTermTailsGeneral} survives at leading radial order, giving rise to the iterative mechanism investigated in this Letter. In what follows, we denote the restriction to the $\log^n$-harmonic sector in equalities and inclusions by an overset $\ell$. This sector is isolated by applying the $\log^n$-harmonic filtering operator
\begin{equation}
    \mathcal{D}_{n}=\prod_{j=0}^{n-2}(D^2+ j(j+1)).
\end{equation}
At 1PM, the non-linear source vanishes and the gravitational field reduces asymptotically to the Liénard-Wiechert field of the scattering particles. We introduce a smooth transition function $F^{\alpha \beta}(u/L, n)$ to interpolate between the incoming and outgoing asymptotic configurations, thereby parametrising the unknown dynamics within the scattering region. At leading order in the radial expansion, we write
\begin{equation}
\begin{aligned}
\!  \!  \! \! \!\mathfrak{h}_{(1)}^{\alpha \beta} &= \dfrac{4}{r} \left( \sum_{a \in \text{in}} \dfrac{m_a v_a^\alpha v_a^\beta}{(q \cdot v_a)}+ F^{\alpha \beta}\!\left(u/L, n \right)   \right) \!\!+ \! \mathcal{O}(r^{-2}),
\end{aligned}
\end{equation}
where $q^\mu \equiv(1, n^i)$. In contrast to the parametrisation adopted in the 2PM analysis of \cite{Compere:2026vvi}, we do not assume that the temporal and angular dependence of the transition function factorise and allow for more general angle-dependent scattering. The transition function satisfies
\begin{equation}
\begin{aligned}
    &\lim_{x \to - \infty} F^{\alpha \beta}(x, n)=0,\\
    &\lim_{x \to + \infty} F^{\alpha \beta}(x, n)=\sum_{a \in \text{out}} \dfrac{m_a v_a^\alpha v_a^\beta}{(q \cdot v_a)} -\sum_{a \in \text{in}} \dfrac{m_a v_a^\alpha v_a^\beta}{(q \cdot v_a)},
\end{aligned}
\end{equation}
and its time derivatives are assumed to be compactly-supported. The logarithmic tails generated by the iterative mechanism will be independent of the precise form of this interpolation.\\

Since the harmonic gauge condition implies, at leading radial order,
\begin{equation}
    q_\alpha \partial_u F^{\alpha \beta}=0,
\end{equation}
the leading term of the source \eqref{Eq:SourceTermTails} is 
\begin{equation} \label{Eq:SourceLeadingExplicit}
    N^{\alpha \beta}[\mathfrak{h}_{(1)}, \mathfrak{h}_{(n-1)}](x)\supset -\dfrac{Q}{r} \partial_u^2 \mathfrak{h}_{(n-1)}^{\alpha \beta}(x) + \mathcal{O}(r^{-3}),
\end{equation}
where $Q \equiv 4 \sum_{a \in \text{in}} m_a (v_a \cdot q) \equiv 4 (P' \cdot q)$. We integrate the leading radial contribution to this interaction against the retarded propagator, which localises the integration region on the past lightcone of the point of observation. This yields
\begin{equation}
\begin{aligned}\label{Eq:RetardedSourceIntegral}
    \mathfrak{h}_{(n)}^{\alpha \beta}(x)& \supset \dfrac{1}{2 \pi} \int du' r' dr' d\Omega'^2 \delta((x-x')^2) \Theta(t-t') \\& \hspace{38 pt} \times (Q(n')\partial_{u'}^2 \mathfrak{h}_{(n-1)}^{\alpha \beta}(x') + O(r'^{-2})).
\end{aligned}
\end{equation}
The computation of the $n$PM gravitational field naturally splits into a matter and a gravitational contribution
\begin{equation}
    \mathfrak{h}_{(n)}^{\alpha \beta} = \mathfrak {h}^{\alpha \beta}_{(n), \text{mat.}} +  \mathfrak {h}^{\alpha \beta}_{(n), \text{grav.}},
\end{equation}
obtained by retarded integration of the matter and non-linear gravitational source, respectively. Although these contributions can be computed separately at a given PM order, they remain coupled through the iterative structure of the Einstein equation as their computation depends on the full lower-PM waveforms.\\

Generalising the 2PM analysis of \cite{Compere:2026vvi}, and the 3PM computation detailed in \cite{Fontaine:Companion}, we organise the leading radial contribution to the $n$PM gravitational field as
\begin{equation}
    \mathfrak{h}_{(n)}^{\alpha \beta} \supset \dfrac{1}{r}\sum_{k=0}^{n-1} \mathfrak{h}^{\alpha \beta}_{(n),k}(u,n) (\log(2r))^k.
\end{equation}
At the asymptotic corners, the logarithmic contributions relevant to our analysis take the form
\begin{equation}
   \left.\mathfrak{h}^{\alpha \beta}_{(n),k}(u,n)\right|_{\mathscr{I}^+_\pm} \supset \dfrac{(\log|u|)^{n-2-k}}{u^{n-1}}\mathfrak{h}^{\alpha \beta}_{(n), k, \pm},
\end{equation}
with $n\geq 2$ and $0\leq k \leq n-2$. Our objective is to determine the contribution to $\mathfrak{h}_{(n),0, \pm}$ generated by the asymptotic matter source and the successive gravitational interactions \eqref{Eq:SourceLeadingExplicit}. Retaining the radial logarithms at intermediate PM orders is essential to our analysis. Although some of these contributions vanish at the asymptotic corners, the hereditary nature of the retarded integral allows them to source asymptotic tails at subsequent PM orders.
\section{Logarithmic tails at $n$PM}
\textbf{Matter contribution to the $n$PM tail --}
At leading radial order, the retarded intersection of the particles' worldlines with the past lightcone of the observation point is determined by
\begin{equation}
    u = -q \cdot X_a(s_a).
\end{equation}
However, this requires knowledge of the gravitational contribution to all lower-PM waveform on the worldlines, as the integral \eqref{Eq:PointStressTensor} involves the determinant of the full metric. Following \cite{Nadai:2026ruw}, we will assume that the metric determinant evaluated along the asymptotic trajectories admits the expansion
\begin{equation}
	\sqrt{-g(X_a(s_a))} = 1 + \sum_{j=1}^{\infty} \sum_{p=0}^{j-1} B_{jp}^{(a)} \dfrac{( \log |s_a|)^p}{s_a^j}. 
\end{equation}
Then, with the asymptotic trajectories \eqref{Eq:Trajectories}, we obtain, in the $\log^n$-harmonic sector, 
\begin{equation}\label{Eq:MatterTail}
\begin{aligned}
  &\mathfrak{h}^{\alpha \beta}_{(n),0, \pm, \text{mat.}}\overset{\ell}{=} 4 (-1)^n \!\!\!\! \sum_{a \in \text{out/in}} \dfrac{m_a v_a^\alpha v_a^\beta}{(q \cdot v_a)} (q \cdot c_a)^{n-1}
\end{aligned}
\end{equation}
for $n \geq 2$. Remarkably, only the leading logarithmic deviation enters this expression. The underlying simplification originates in the inverse powers of $s_a$ appearing in the higher-order logarithmic trajectory corrections, which translate into positive powers of $(q \cdot v_a)$ upon solving the retarded condition. The resulting cancellation of the Liénard-Wiechert denominator leaves angular polynomials of degree at most $n-2$ that are annihilated by $\mathcal{D}_n$.\\

\textbf{Gravitational contribution to the $n$PM tail --}
We now turn to the integration of the non-linear source \eqref{Eq:RetardedSourceIntegral}. The radial integral can be performed explicitly using the lightcone-localising delta distribution:
\begin{equation}
	\delta\!\left((x-x')^2\right) = \dfrac{\delta(r'-r'_*)}{2\left|(u-u') + r(1-\vec{n} \cdot \vec{n}') \right|} \label{Eq:GravDelta}
\end{equation}
with
\begin{equation}
	r'_*\equiv \dfrac{(u-u')(2r + u-u')}{2((u-u')+ r(1-\vec{n} \cdot \vec{n}'))}. \label{Eq:GravRadiusLightcone}
\end{equation}
Retaining the leading radial contribution to the non-linear source and inserting the $(n-1)$PM waveform, we obtain
\begin{equation}
\begin{aligned}
   \hspace{-4 pt} \mathfrak{h}_{(n), \text{grav.}}^{\alpha \beta}(x)& \supset \! \dfrac{1}{4 \pi} \! \int_{-\infty}^u \! \! \! \! \! du' \! \! \int \! \! d\Omega' \sum_{k=0}^{n-2} \partial_{u'}^2 \mathfrak{h}_{(n-1),k}^{\alpha \beta}(u',n') \\& \hspace{30 pt} \times Q(n') \dfrac{(\log(2r'_*))^k}{(u-u') + r(1- \vec{n} \cdot \vec{n}')}.
\end{aligned}
\end{equation}
As already shown in \cite{Compere:2026vvi},  the large-$r$ expansion of the retarded integral is non-uniform in the collinear regime. We isolate its singular contribution by decomposing the angular dependence of the numerator into its value at $ n'= n$ and the remaining angular difference. The latter vanishes in the collinear limit, rendering the corresponding angular integral convergent. Consequently, the collinear contribution generates an additional logarithmic power relative to the non-collinear contribution. We therefore retain the collinear value of the numerator, perform the angular integration exactly, and subsequently take the large-$r$ limit. This yields
\begin{equation}
\begin{aligned}
    & \int d \Omega' \dfrac{\left( \log\left[\frac{(u-u')(2r+u-u')}{(u-u')+ r(1- \vec{n} \cdot \vec{n}')}\right] \right)^k}{(u-u')+ r(1- \vec{n} \cdot \vec{n}')}=\dfrac{2 \pi}{r (k+1)}\\ 
     &\hspace{27 pt}
    \times \left(\log^{k+1}(2r) - \log^{k+1}(u-u') \right) +\mathcal{O}(r^{-2}).
\end{aligned}
\end{equation}
We thus obtain the following master retarded integral governing the successive collinearly enhanced gravitational interactions. Together with the asymptotic matter contribution \eqref{Eq:MatterTail}, it defines an iterative mechanism for generating the logarithmic tails at arbitrary fixed PM order:
\begin{equation}\label{Eq:MasterIntegral}
\begin{aligned}
   \hspace{-5 pt} \mathfrak{h}_{(n), \text{grav.}}^{\alpha \beta}(x)& \!\supset  \! \sum_{k=0}^{n-2} \! \dfrac{Q}{2r(k+1)} \! \int_{-\infty}^u \!  \!\! \!\!du'  \partial_{u'}^2 \mathfrak{h}_{(n-1),k}^{\alpha \beta}(u',n) \\& \hspace{23 pt}  \times \left(\log^{k+1}(2r) - \log^{k+1}(u-u') \right).
\end{aligned}
\end{equation}
At large negative $u$, the integration domain lies entirely within the asymptotic past. Rescaling the integration variable as $u'=ux$ allows us to extract the highest logarithmic power directly. We find a universal early-time tail expressed entirely in terms of the lower-PM ingoing matter coefficients:
\begin{equation}\label{Eq:PastnPMTail}
\begin{aligned}
     \mathfrak{h}_{(n),0,-}^{\alpha \beta} &\overset{\ell}{=} \mathfrak{h}^{\alpha \beta}_{(n),0,-,\text{mat.}}+ \sum_{k=0}^{n-3} \dfrac{Q(n-2)}{2(k+1)} \mathfrak{h}^{\alpha \beta}_{(n-1),k,-}\\
     &= \sum_{m=2}^{n} \binom{n-2}{m-2} \left(\dfrac{Q}{2} \right)^{n-m} \mathfrak{h}_{(m),0,-, \text{mat.}}^{\alpha \beta}.
\end{aligned}
\end{equation}
At large positive $u$, the evaluation of the retarded integral requires splitting the integration domain into incoming, finite-time and outgoing intervals:
\begin{equation}
    \int_{-\infty}^u = \int_{-\infty}^{-U} + \int_{-U}^U + \int_U^u,
\end{equation}
where $U$ is such that $u \geq U \geq L$. In the asymptotic intervals, the logarithmic expansion must account for the relative magnitudes of $u$ and $|u'|$. In the finite-time interval, only the highest radial logarithmic coefficient of the $(n-1)$PM waveform contributes to the logarithmic order under consideration. Its contribution reduces, upon successive integrations by parts, to the difference between the asymptotic values of the transition function. Combining the three intervals, the dependence on the separation scale $U$ drops out, and we obtain a universal late-time tail expressed entirely in terms of the ingoing and outgoing matter coefficients up to $n$PM order:
\begin{equation}\label{Eq:FuturenPMTail}
\begin{aligned}
    &\mathfrak{h}^{\alpha \beta}_{(n),0, +} \overset{\ell}{=} \sum_{m=1}^n \left(\dfrac{Q}{2}\right)^{n-m} (1- 2 \delta_{m1}) \\ &\hspace{-10 pt}\times\left[\binom{n-1}{m-1}\mathfrak{h}^{\alpha \beta}_{(m), 0, +,\text{mat.}} - \binom{n-2}{m-1}\mathfrak{h}^{\alpha \beta}_{(m),0, -, \text{mat.}}  \right].
\end{aligned}
\end{equation}
The special status of $m=1$ in this expression can be traced back to the fact that the 1PM and 2PM matter contributions share the same overall sign instead of extending the $(-1)^n$ behaviour of \eqref{Eq:MatterTail} all the way down to $n=1$.\\

Equations \eqref{Eq:PastnPMTail} and \eqref{Eq:FuturenPMTail} constitute the main results of the iterative construction. Despite the hereditary nature of the retarded integrals and the dependence of the intermediate PM waveforms on the scattering dynamics, the resulting logarithmic tails depend exclusively on the asymptotic scattering data. In the following Section, we show that these expressions reproduce the common harmonic sector of the all-order relativistic conjectures of \cite{Alessio:2024onn} and \cite{Karan:2026jzs}.
\section{Harmonic restriction of the all-order conjectures}
\textbf{Comparison with our results --} We now compare the logarithmic tails generated by our iterative construction with the all-order relativistic conjectures of \cite{Alessio:2024onn, Karan:2026jzs}. Although these conjectures differ for generic multiparticle scattering, we will show that their discrepancy is confined to the $\ell\leq n-2$ harmonics of the $n$PM logarithmic tail. We first consider the frequency-space formulation of \cite{Karan:2026jzs}:
\begin{equation}\label{Eq:WaveformMomentumSpace}
\begin{aligned}
    \tilde{e}^{\mu \nu}(\omega) =& - \exp \left\{-2 i G \omega \log(\omega + i \epsilon) \sum_{a\in \text{out} }(p_a \cdot q)  \right\}\\
    &\times \sum_{k\geq 0} \dfrac{1}{k!} A^{\mu \nu}_{(k)} (-i \omega)^{k-1} (\log(\omega + i \epsilon))^k\\
    &- \exp \left\{-2 i G \omega \log(\omega + i \epsilon) \sum_{a\in \text{in} }(p_a \cdot q)  \right\}\\
    &\times\sum_{k\geq 0} \dfrac{1}{k!} B^{\mu \nu}_{(k)} (i \omega)^{k-1} (\log(\omega - i \epsilon))^k.
\end{aligned}
\end{equation}
In this construction, the coefficients $A^{\mu \nu}_{(k)}$ and $B^{\mu \nu}_{(k)}$ determining the waveform are obtained, for $k\geq 1$, through two generating functions $\mathcal{K}_X$ and $\mathcal{K}_H$, while the leading soft coefficients are given by 
\begin{equation}
    A^{\mu \nu}_{(0)} = \dfrac{2 G}{r} \sum_{a \in \text{out}} \dfrac{p_a^\mu p_a^\nu}{(q\cdot p_a)}, \; \;   B^{\mu \nu}_{(0)} = \dfrac{2 G}{r} \sum_{a \in \text{in}} \dfrac{p_a^\mu p_a^\nu}{(q\cdot p_a)}.\label{Eq:LeadingSoft0}
\end{equation}
Here, $p^\mu_a$ refers to the momentum of the massive ingoing and massive or massless outgoing particles. In \cite{Fontaine:Companion}, we show explicitly that only the generating function $\mathcal{K}_X$ can contribute to the $\log^n$-harmonic sector. In this sector, we find
\begin{equation}
\begin{aligned}
         &A_{(k)}^{\mu \nu}\overset{\ell}{=}\dfrac{1}{r} \sum_{a\in \text{out}}2G (-1)^{k} p_a^\mu p_a^\nu  \dfrac{(q \cdot C_a)^{k}}{(q \cdot p_a)},\\
          &B_{(k)}^{\mu \nu}\overset{\ell}{=}\dfrac{1}{r} \sum_{a\in \text{in}}2G (-1)^{k} p_a^\mu p_a^\nu  \dfrac{(q \cdot C_a)^{k}}{(q \cdot p_a)},
    \end{aligned}
\end{equation}
where $C_a^\mu$ is the logarithmic deviation coefficient of \cite{Sahoo:2021ctw, Karan:2026jzs} 
\begin{equation}\label{Eq:TrajectoryLogConjecture}
    C_a^\mu \equiv G \sum_{b\neq a}\left(2\gamma_{ab}p_b^\mu - \dfrac{p_a^2 (p_b^2)^2}{D_{ab}^3}p_a^\mu \right),
\end{equation}
with 
\begin{equation}
\begin{aligned}
    &D_{ab}\equiv \sqrt{(p_a \cdot p_b)^2 - p_a^2 p_b^2},\\
    &\gamma_{ab} \equiv \dfrac{(p_a \cdot p_b)\left(\frac32 p_a^2 p_b^2 - (p_a \cdot p_b)^2 \right)}{D_{ab}^3},
\end{aligned}
\end{equation}
and where the sum on the particles $b$ runs over the same asymptotic branch as $a$. For a set of massive particles only, this reduces to 
\begin{equation}
    C_a^\mu = G \eta_a c_a^\mu, \label{Eq:LogDevAllMassive}
\end{equation}
with $\eta_a=\pm 1$ for outgoing and ingoing particles, respectively. Interestingly, the earlier all-order conjecture of \cite{Alessio:2024onn}, although inequivalent to that of \cite{Karan:2026jzs} for generic multiparticle scattering, reduces to the same expressions in the $\log^n$-harmonic sector. Indeed, all terms containing a factor $(q\cdot p_a)$ in the numerator of the conjectured soft coefficients yield, upon cancellation of the denominator, angular polynomials of degree at most $n-2$. The discrepancy between the two conjectures is therefore entirely confined to the harmonic sector annihilated by $\mathcal D_n$.\\

Using the Fourier transform identities of, \textit{e.g.} \cite{Sahoo:2020ryf, Karan:2026jzs}, we obtain the early- and late-time asymptotic tails of the conjectured waveform in the $\log^n$-harmonic sector:
\begin{equation}\label{Eq:ConjecturePastWaveform}
\begin{aligned}
   \left. \mathfrak{h}^{\mu \nu}\right|_{\mathscr{I}^+_-} &-\overset{\ell}{\supset} \sum_{n=2}^{\infty}\dfrac{4G (\log |u|)^{n-2}}{r u^{n-1}} \sum_{a \in \text{in}}\sum_{k=1}^{n-1} \dfrac{p_a^\mu p_a^\nu}{(q \cdot p_a)}\\
   & \times \binom{n-2}{k-1} \left(2G (P \cdot q) \right)^{n-1-k} (q \cdot C_a)^k
\end{aligned}
\end{equation}
and
\begin{equation}
\begin{aligned}\label{Eq:ConjectureFutureWaveform}
   \left. \mathfrak{h}^{\mu \nu}\right|_{\mathscr{I}^+_+} &\overset{\ell}{\supset}-\sum_{n=2}^{+\infty}\dfrac{4G (\log |u|)^{n-2}}{r u^{n-1}} \left[ \sum_{a \in \text{out}}\sum_{k=0}^{n-1} \dfrac{p_a^\mu p_a^\nu}{(q \cdot p_a)} \right.\\
  & \times\left. \binom{n-1}{k}\left(2G (P' \cdot q) \right)^{n-1-k} (-q \cdot C_a)^k \right. \\
  &\left.- \sum_{a \in \text{in}}\sum_{k=0}^{n-2} \dfrac{p_a^\mu p_a^\nu}{(q \cdot p_a)} \binom{n-2}{k} \right.\\
  & \hspace{47 pt} \times \left.\left(2G (P \cdot q) \right)^{n-1-k} (q \cdot C_a)^k\right].
\end{aligned}
\end{equation}
In these expressions, $P'^\mu\equiv\sum_{a\in\mathrm{in}}p_a^\mu$ and $P^\mu\equiv\sum_{a\in\mathrm{out}}p_a^\mu=P^\mu_{\mathrm{mass.}}+P^\mu_{\mathrm{rad.}}$, where $P^\mu_{\mathrm{rad.}}$ denotes the momentum carried away by gravitational radiation. At the leading PM order at which each logarithmic tail appears, the radiated momentum is PM-subleading, such that $P^\mu=P'^\mu$ and $p_a^\mu=m_av_a^\mu$ for the massive particles at the required order. Using \eqref{Eq:LogDevAllMassive}, the early- and late-time tails Eqs. \eqref{Eq:ConjecturePastWaveform} and \eqref{Eq:ConjectureFutureWaveform} then reproduce our fixed-PM results Eqs. \eqref{Eq:PastnPMTail} and \eqref{Eq:FuturenPMTail}, respectively. We have therefore reproduced the common harmonic sector of the all-order conjectures \cite{Alessio:2024onn, Karan:2026jzs} at the leading PM order at which each tail appears. This agreement reveals a remarkably simple structure underlying the successive generation of logarithmic tails in the non-linear Einstein equations.

\textbf{Outgoing massless particles and logarithmic translation invariance --}
We now examine two properties of the $\log^n$-harmonic sector of the full relativistic conjectures without restricting to their leading PM order. Performing the binomial sums in \eqref{Eq:ConjecturePastWaveform} and \eqref{Eq:ConjectureFutureWaveform}, we recast the early- and late-time tails as 
\begin{equation}\label{Eq:ConjecturePastWaveform2}
\begin{aligned}
   \left. \mathfrak{h}^{\mu \nu}\right|_{\mathscr{I}^+_-} &\overset{\ell}{\supset} -\dfrac{4 G}{r} \sum_{k=1}^{\infty}\dfrac{(\log |u|)^{k-1}}{ u^{k}} \sum_{a \in \text{in}} \dfrac{p_a^\mu p_a^\nu}{(q \cdot p_a)}\\
   & \times (q \cdot C_a) \left(2G (P \cdot q) + q\cdot C_a\right)^{k-1} 
\end{aligned}
\end{equation}
and 
\begin{equation}\label{Eq:ConjectureFutureWaveform2}
\hspace{-5 pt}\begin{aligned}
   &\left. \mathfrak{h}^{\mu \nu}\right|_{\mathscr{I}^+_+} \overset{\ell}{\supset} -\dfrac{4 G}{r} \sum_{k=1}^{\infty}\dfrac{ (\log |u|)^{k-1}}{ u^{k}}\\
   & \times \left[ \sum_{a \in \text{out}} \dfrac{p_a^\mu p_a^\nu}{(q \cdot p_a)} \left(2G (P \cdot q) - q\cdot C_a\right)^{k}  \right. \\
  & \left.- \sum_{a \in \text{in}} \dfrac{p_a^\mu p_a^\nu}{(q \cdot p_a)} 2 G (P' \cdot q)\left(2G (P' \cdot q) + q\cdot C_a\right)^{k-1}  \right].
\end{aligned}
\end{equation}
The explicit dependence on outgoing massless momenta was shown to cancel from the $1/u$ and $(\log|u|)/u^2$ tails in \cite{Sahoo:2018lxl,Sahoo:2021ctw}. We now establish that this cancellation extends to arbitrary logarithmic order in the $\log^n$-harmonic sector of the conjectured waveform. To this end, we distinguish between outgoing massive and massless particles. For an outgoing massive particle $a$, the logarithmic deviation coefficient reads
\begin{equation}
    C_a^\mu = Gc_a^\mu + 2 G P^\mu_{\text{rad.}}.
\end{equation}
For an outgoing massless particle $a$, setting $p_a^2=0$ in \eqref{Eq:TrajectoryLogConjecture} yields
\begin{equation}
    C_a^\mu = 2G \sum_{b \in \text{out}}^{b \neq a} p_b^\mu  = 2G(P^\mu_{\text{mass.}} + P^\mu_{\text{rad.}} -p_a^\mu).
\end{equation}
Then, for outgoing massive particles, the combination entering the outgoing sum in  \eqref{Eq:ConjectureFutureWaveform2} reduces to
\begin{equation}
    2G (P \cdot q) - q\cdot C_a= 2G (P_\text{mass.} \cdot q) - G(q \cdot c_a).
\end{equation}
For outgoing massless particles, 
\begin{equation}
    2G (P \cdot q) - q\cdot C_a= 2G (q \cdot p_a).
\end{equation}
The corresponding contribution in \eqref{Eq:ConjectureFutureWaveform2} is polynomial in $q^\mu$ of degree $k-1$ and is therefore excluded by the $\log^n$-harmonic sector. Consequently, the explicit dependence on outgoing massless momenta cancels from the $\log^n$-harmonic sector at arbitrary logarithmic order, generalising the results of \cite{Sahoo:2018lxl,Sahoo:2021ctw}.\\

We finally turn to the logarithmic translation invariance of the soft coefficients. Taking the difference between the late- and early-time logarithmic tail coefficients, \eqref{Eq:ConjectureFutureWaveform2} and \eqref{Eq:ConjecturePastWaveform2} respectively, yields the particularly simple expression
\begin{equation} \label{Eq:DifferenceCornerConjecture}
    \begin{aligned}
    & \left. \mathfrak{h}^{\mu \nu}\right|_{\mathscr{I}^+_+}- \left. \mathfrak{h}^{\mu \nu}\right|_{\mathscr{I}^+_-} \overset{\ell}{\supset} -\dfrac{4 G}{r} \sum_{k=1}^{\infty} \dfrac{(\log |{u}|)^{k-1}}{u^k}\\
     &\times  \left[ \sum_{a\in \text{out}} \dfrac{p_a^\mu p_a^\nu}{(q \cdot p_a)}\left(2G(P \cdot q) - q \cdot C_a \right)^k \right.\\
     &\left. \hspace{45 pt}-\sum_{a\in \text{in}}\dfrac{p_a^\mu p_a^\nu}{(q \cdot p_a)}\left(2G(P' \cdot q) + q \cdot C_a \right)^k  \right].
    \end{aligned}
\end{equation}
The harmonic coordinates employed here select a particular logarithmic translation frame in which the logarithmic deviation vector associated with future null infinity is given by \cite{Boschetti:2025tru}: 
\begin{equation}
    c^\mu_{\mathscr{I}^+} \equiv 2G P^\mu = 2G P'^\mu,
\end{equation}
where the second equality follows from total four-momentum conservation. Adapting the transformation laws (4.12) of \cite{Boschetti:2025tru} to the trajectory conventions of \cite{Karan:2026jzs}, the action of a logarithmic translation parametrised by $L^\mu$ on the deviation coefficients and asymptotic momenta reads
\begin{equation}
    \delta_L c^\mu_{\mathscr{I}^+} = - L^\mu, \quad \delta_L C_a^\mu = -\eta_a L^\mu, \quad \delta_L p_a^\mu=0.
\end{equation}
It follows that
\begin{equation}
    \delta_L \left( c^\mu_{\mathscr{I}^+} - \eta_a C_a^\mu\right) =0,
\end{equation}
so that each summand in \eqref{Eq:DifferenceCornerConjecture} is separately invariant under logarithmic translations. The logarithmic translation invariance of the conjectured soft coefficients is thus manifest at arbitrary logarithmic order in the $\log^n$-harmonic sector. One can also show that the conjectured recurrence relation Eq. (5.6) of \cite{Boschetti:2025tru} is respected in the $\log^n$-harmonic sector. 
\section{Conclusions}
In this Letter, we have uncovered a simple iterative mechanism generating logarithmic asymptotic tails of the gravitational waveform at arbitrary fixed post-Minkowskian order. The interplay between the logarithmic deviations of the asymptotic particle trajectories and the successive collinearly enhanced interactions of the gravitational field gives rise to an infinite tower of early- and late-time logarithmic tails. Remarkably, upon restriction to the $\ell\geq n-1$ harmonic sector at $n$PM order, these tails reproduce the common sector of two otherwise inequivalent all-order conjectures for the classical logarithmic soft graviton theorems \cite{Alessio:2024onn, Karan:2026jzs}. Our results reveal a simple structure underlying the generation of logarithmic tails in the non-linear Einstein equations, while a complete classification of potentially competing contributions remains an open problem. Further steps towards this goal and technical details of the present derivation will be presented in a companion paper \cite{Fontaine:Companion}.\\

Beyond the fixed-PM approximation, we have established two properties of the common harmonic sector of the conjectured waveform at arbitrary logarithmic order: the cancellation of its explicit dependence on outgoing massless momenta and the manifest logarithmic translation invariance of the difference between its early- and late-time tail coefficients.\\

Beyond their implications for gravitational waveforms, these results raise the question of the geometrical and symmetry interpretation of the higher-order logarithmic soft theorems. The multipolar sector here is particularly suited to addressing this question, as it is precisely the sector that survives the angular differential operators governing the homogeneous radial evolution of the gravitational field. In forthcoming work \cite{Fontaine:FollowUp}, we will investigate how this infinite tower of logarithmic tails gives rise to antipodal matching conditions and their associated conservation laws at spatial infinity. \\ 

\textbf{Acknowledgements --}
DF would like to thank Geoffrey Compère and Ali Seraj for useful discussions, as well as Marc Geiller for feedback on this letter. The work of DF is supported by the ANR PRC project
“GeneraSyOn” (ANR-25-CE57-6085). 
\bibliography{apssamp}

\end{document}